\pdfoutput=1
\documentclass[conference]{IEEEtran}
\IEEEoverridecommandlockouts

\usepackage{cite}
\usepackage{amsmath,amssymb,amsfonts}
\usepackage{graphicx}
\usepackage{textcomp}
\usepackage{multirow}
\usepackage{pifont}
\usepackage{booktabs}
\usepackage{array}
\usepackage{url}
\usepackage[colorlinks=true, urlcolor=blue, citecolor=black, linkcolor=black]{hyperref}
\usepackage[caption=false,font=footnotesize]{subfig}
\usepackage[table]{xcolor}

\usepackage[most]{tcolorbox}
\definecolor{hivefill}{RGB}{254,246,231}
\definecolor{hiveframe}{RGB}{204,122,0}
\newtcolorbox{takeawaybox}{enhanced, colback=hivefill, colframe=hiveframe, boxrule=0.5pt, arc=2pt,
  left=4pt, right=4pt, top=3pt, bottom=3pt, before skip=6pt, after skip=6pt}
\newcommand{\takeaway}[1]{\begin{takeawaybox}\textbf{Takeaway:} \textit{#1}\end{takeawaybox}}

\begin{document}

\title{HIVE-FL: Interactive System-Level Design-Space Exploration for Federated Vision on Heterogeneous Edge Cluster}

\author{\IEEEauthorblockN{{Lydia D. Obeng\qquad Piratla Sai Sudha\qquad Jyotikrishna Dass}}
\IEEEauthorblockA{{\textit{School of Electrical, Computing \& Software Engineering, University of Arizona, Tucson, USA}}\\
{Email: \texttt{\{ldobeng, piratlasudha, jdass\}}@arizona.edu}}}

\maketitle
\begin{abstract}
Deploying federated learning (FL) for vision on heterogeneous edge clusters requires balancing accuracy, latency, energy, and client fairness, but benchmarks report static measurements and interactive tools omit device cost. Profiling 234 runs on an 8-board Jetson cluster (4$\times$ AGX Orin, 4$\times$ Orin Nano), we find equally accurate configurations differ by up to 5$\times$ in energy-to-target and over 10 points in worst-client accuracy. We propose HIVE-FL, an interactive design-space exploration framework that selects algorithms, models, and batch sizes under user-defined accuracy, latency, energy, and fairness constraints. On a held-out seed, its selections satisfy every constraint in all 448 feasible queries, whereas single-seed selection fails 9\% and accuracy-first selection fails 9\%; on Fed-ISIC2019, the accuracy-first picks also need 1.6$\times$ the energy and 2.2$\times$ the time of HIVE-FL's picks.
\end{abstract}


\section{Introduction}
\label{sec:intro}

Federated learning (FL) is increasingly deployed on edge hardware~\cite{mcmahan2017,kairouz2021,bonawitz2019},
where a practitioner must choose a model, aggregation algorithm, and batch
size that reach an accuracy target within latency and energy budgets while
still serving the weakest clients. These choices interact in ways that are
hard to anticipate. On our physical cluster, a batch size that halves
energy-to-target for one algorithm stalls another tuned at a different batch
size. On a cross-silo medical workload, the accurate configuration
leaves the weakest hospital at 39.6\% accuracy, while an equally
accurate one reaches 50.2\%.

The community has studied each part of this problem, but in isolation.
Heterogeneity benchmarks characterize statistical and device heterogeneity
largely in simulation~\cite{caldas2018,lai2022,li2022niid,zhang2024flhetbench},
device-level studies measure latency and energy on physical
hardware~\cite{woisetschlager2024fledge,bozic2024colext,pracmh}, and interactive
tools make FL training explorable~\cite{maurer2025infl_ux,shan2026flplayground,li2022hflens,wang2023hetvis,zhang2025fedcare}.
None of them connects these measurements to a deployment decision. There is
no established way to select an FL configuration under explicit latency,
energy, and fairness budgets, so practitioners fall back on final-accuracy
rankings or repeated trial deployments.

\begin{figure*}[t]
\centering
\includegraphics[width=0.8\textwidth]{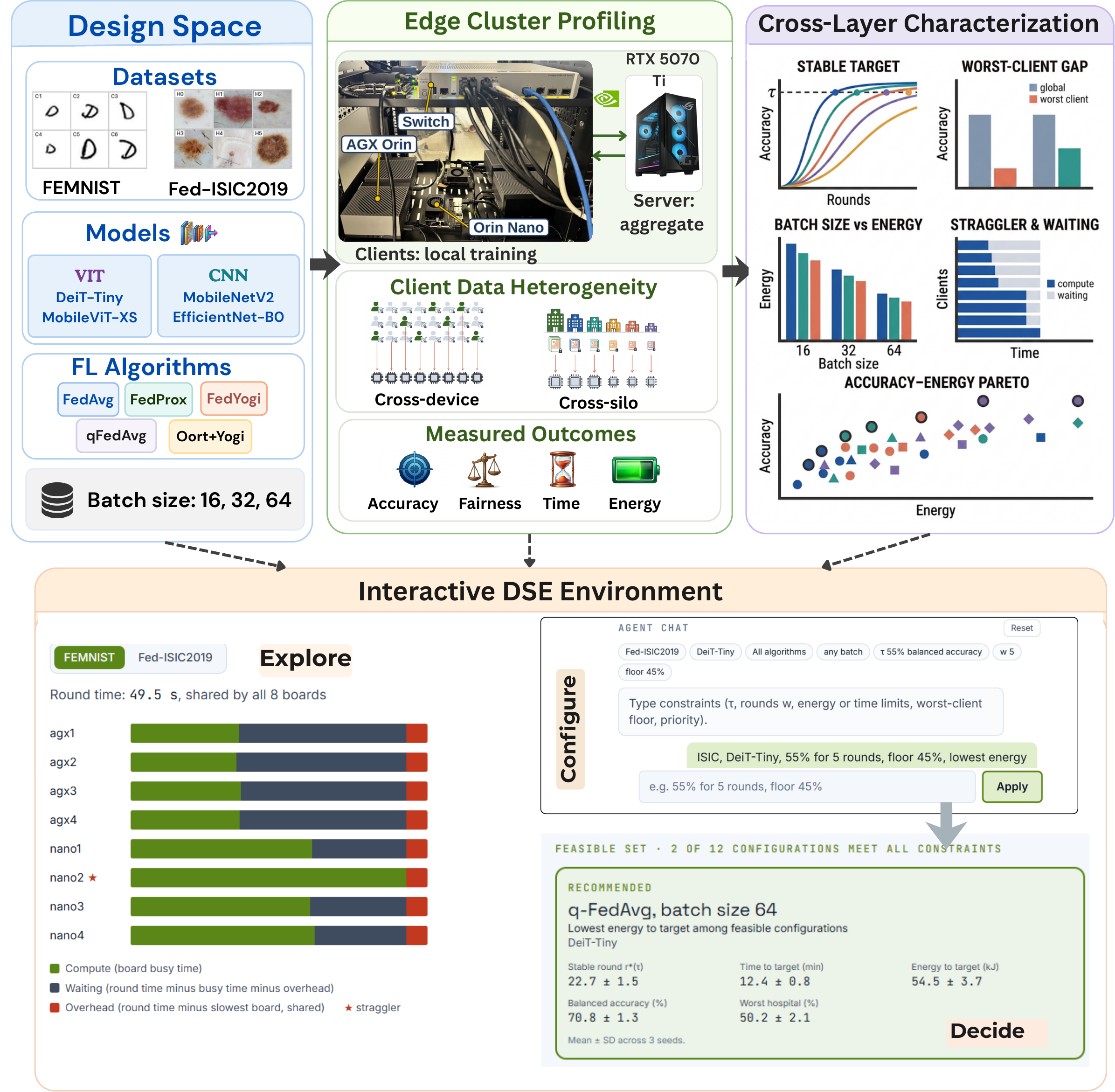}
\caption[Overview of HIVE-FL]{Overview of HIVE-FL. The design space (datasets, vision models, FL algorithms, batch sizes) is profiled on a physical heterogeneous edge cluster, and the measurements drive a cross-layer characterization and the interactive DSE environment (Explore, Configure, Decide). Fed-ISIC2019 images from the ISIC 2019 challenge via FLamby~\cite{ogier2022flamby} and FEMNIST from LEAF~\cite{caldas2018}. Interactive demo: \href{https://hive-fl-explorer-v2.vercel.app}{https://hive-fl-explorer-v2.vercel.app}.}
\label{fig:overview}
\end{figure*}

Answering this question requires measurements that few can afford to
collect, since every point in the design space is a multi-round training run
on physical boards. We propose \textbf{HIVE-FL}, an interactive
design-space exploration (DSE) framework that turns this cost into a one-time
investment. We profile the design space once on an instrumented heterogeneous
edge cluster, and practitioners then query it with their own constraints
before deploying on that cluster (Fig.~\ref{fig:overview}).

In summary, this paper makes the following contributions:
\begin{itemize}
 \item \textbf{HIVE-FL, an interactive DSE framework grounded in physical
 measurement.} HIVE-FL couples an 8-board heterogeneous Jetson cluster,
 instrumented with per-board power and timing telemetry, with an interactive
 Explore, Configure, and Decide workflow. Unlike static benchmarks and
 interactive tools that ignore device cost, HIVE-FL derives every view and
recommendation from hardware-measured runs (Table~\ref{tab:position_new}).

 \item \textbf{Explore: hardware-grounded trade-off analysis.} Explore jointly
 exposes the accuracy--energy Pareto frontier, stable-target convergence,
 worst-client fairness, and per-board compute, waiting, and overhead. Across workloads, it shows that equally accurate configurations can differ by
 up to 5$\times$ in energy-to-target and by over 10 points in worst-client accuracy.

 \item \textbf{Configure: user-defined, constraint-aware design spaces.}
 Configure turns an accuracy target, latency and energy budgets, and a
 worst-client floor into a feasible set that must hold on every seed. It also
 detects conflicting requirements before deployment. For example, on Fed-ISIC2019, no configuration keeps the weakest hospital above
45\% balanced accuracy within a 30\,kJ energy budget, because the configurations
that achieve 45\% need about twice that energy.

 \item \textbf{Decide: priority-driven selection, validated on held-out runs.}
 Decide selects the feasible configuration that best meets the user's
 priority and groups statistical ties. On an unseen seed, its choices meet every constraint in all 448 queries.
Choosing the most accurate configuration while ignoring the constraints fails
9\% of queries and, on Fed-ISIC2019, needs 1.6$\times$ the energy of HIVE-FL's pick, and checking the constraints on only one seed fails 9\%.
\end{itemize}

\section{Background and Related Work}
\label{sec:related}

\textbf{FL under heterogeneity.} Clients in edge FL differ in data distribution and compute capability. FedProx~\cite{li2020fedprox}, FedYogi~\cite{reddi2021}, and q-FedAvg~\cite{li2020qffl} address statistical heterogeneity, and Oort~\cite{lai2021oort} selects participants by statistical and system utility, but these methods are mostly evaluated on fixed-round accuracy or simulated time, hiding their energy cost on physical hardware. FedGPO~\cite{kim2022fedgpo} tunes batch size, local epochs, and participation for energy, but optimizes a fixed objective inside training rather than letting practitioners select under their own constraints.

\textbf{FL benchmarks.} Benchmarks and system studies such as FLHetBench~\cite{zhang2024flhetbench}, AdaptiveFL~\cite{fladapt}, PracMHBench~\cite{pracmh}, CoLExT~\cite{bozic2024colext}, and FLEdge~\cite{woisetschlager2024fledge} evaluate algorithms under data and device heterogeneity. FLHetBench relies on simulated execution, whereas PracMHBench, CoLExT, and FLEdge measure execution on physical hardware, with CoLExT and FLEdge additionally capturing training energy. However, these benchmarks yield static performance snapshots. None exposes the accuracy-energy Pareto frontier, correlates client-level fairness with hardware overhead, or helps practitioners select a configuration that satisfies given deployment constraints.

\textbf{Interactive FL tools.} InFL-UX~\cite{maurer2025infl_ux} and FL Playground~\cite{shan2026flplayground} facilitate interactive model training and visualization, while visual-analytics systems support the monitoring and diagnosis of running FL jobs~\cite{li2022hflens,wang2023hetvis,zhang2025fedcare}. Despite their utility, these tools operate without hardware-measured telemetry, meaning the trade-offs they visualize remain algorithmic and do not reflect physical edge constraints. Existing FL benchmarks measure performance but leave configuration selection to the user, while interactive tools support exploration without hardware-measured constraints. HIVE-FL bridges this gap by coupling hardware-measured accuracy, latency, and energy with client-fairness metrics, Pareto analysis, and interactive, constraint-aware design space exploration.

\newcommand{\cmark}{\textcolor{green!60!black}{\ding{51}}}
\newcommand{\xmark}{\textcolor{red!75!black}{\ding{55}}}

\definecolor{hiveborder}{RGB}{45,105,160}
\newcolumntype{C}{>{\centering\arraybackslash}p{0.55cm}}

\begin{table}[t]
\caption{Comparison of FL benchmarks and interactive systems.
\cmark{} = supported; \xmark{} = absent or not reported.}
\label{tab:position_new}
\centering
\scriptsize
\setlength{\tabcolsep}{1pt}
\renewcommand{\arraystretch}{1.12}

\begin{tabular}{@{}l*{7}{C}>{\columncolor{green!8}}C@{}}
\toprule
& \multicolumn{5}{c}{\textbf{FL benchmarks}}
& \multicolumn{2}{c}{\shortstack{\textbf{Interactive}\\\textbf{tools}}}
& \\
\cmidrule(lr){2-6}\cmidrule(lr){7-8}

\textbf{Criteria}
& \rotatebox{90}{FLHetBench}
& \rotatebox{90}{AdaptiveFL}
& \rotatebox{90}{PracMH}
& \rotatebox{90}{CoLExT}
& \rotatebox{90}{FLEdge}
& \rotatebox{90}{InFL-UX}
& \rotatebox{90}{FL Playground}
& \rotatebox{90}{\textbf{HIVE-FL}} \\
\midrule

\multicolumn{8}{@{}l}{\textit{Benchmark scope}} & \\
Multiple FL algorithms
& \cmark & \cmark & \cmark & \cmark & \cmark & \xmark & \cmark & \cmark\\
Various hardware devices
& \xmark & \cmark & \cmark & \cmark & \cmark & \xmark & \xmark & \cmark\\
\midrule

\multicolumn{8}{@{}l}{\textit{Measured performance}} & \\
Execution-time evaluation
& \cmark & \xmark & \cmark & \cmark & \cmark & \xmark & \xmark & \cmark\\
Hardware-measured energy
& \xmark & \xmark & \xmark & \cmark & \cmark & \xmark & \xmark & \cmark\\
Client-accuracy fairness
& \xmark & \xmark & \cmark & \xmark & \xmark & \xmark & \xmark & \cmark\\
\midrule

\multicolumn{8}{@{}l}{\textit{Platform-specific analysis}} & \\
Data-device heterogeneity
& \cmark & \cmark & \cmark & \cmark & \cmark & \xmark & \xmark & \cmark\\
Batch-size sensitivity
& \xmark & \xmark & \xmark & \xmark & \cmark & \xmark & \xmark & \cmark\\
Convergence stability
& \xmark & \xmark & \xmark & \xmark & \xmark & \xmark & \xmark & \cmark\\
Accuracy-energy Pareto frontier
& \xmark & \xmark & \xmark & \xmark & \xmark & \xmark & \xmark & \cmark\\
\midrule

\multicolumn{8}{@{}l}{\textit{Interactive web toolkit}} & \\
Interactive visual exploration
& \xmark & \xmark & \xmark & \xmark & \xmark & \cmark & \cmark & \cmark\\
User-defined configurations
& \xmark & \xmark & \xmark & \xmark & \xmark & \xmark & \xmark & \cmark\\
Constraint-aware decision support
& \xmark & \xmark & \xmark & \xmark & \xmark & \xmark & \xmark & \cmark\\
\bottomrule
\end{tabular}
\end{table}

\section{The HIVE-FL DSE Framework}
\label{sec:framework}

HIVE-FL comprises three interacting layers (Fig.~\ref{fig:overview}): a physical heterogeneous edge cluster for federated training execution, a telemetry pipeline that captures per-round, client-level accuracy, latency, and energy profiles, and a DSE query engine that translates these empirical measurements into constraint-aware configuration recommendations.

\subsection{Physical Testbed and Telemetry Pipeline}
\label{sec:testbed_pipeline}

\textbf{Heterogeneous edge cluster.}  The hardware testbed consists of an eight-board FL cluster spanning three compute tiers of NVIDIA Jetson devices: four Jetson AGX Orin modules in MAXN mode with 205\,GB/s peak memory bandwidth, three Jetson Orin Nano 8\,GB modules at the MAXN SUPER clock limits with a 1020\,MHz GPU, and one Orin Nano 8\,GB module at the 15\,W clock limits with a 612\,MHz GPU, with 102\,GB/s and 68\,GB/s peak memory bandwidth, respectively. A desktop workstation equipped with an NVIDIA RTX 5070 Ti serves as the central aggregator and evaluates the global model on the held-out test set. Nodes communicate over a 1\,Gbps wired network, with federated orchestration managed by NVIDIA FLARE 2.4.2~\cite{roth2022}, a production framework comparable to Flower~\cite{beutel2020flower} and FedML~\cite{he2020fedml}. Rounds are synchronous, so the server aggregates only after every participating board returns its update.

\textbf{Telemetry pipeline.} Each board runs a power logger alongside training that samples its onboard INA3221 monitors at 10\,Hz. On the Orin Nano we read the total module input (VDD\_IN). The AGX Orin has no total-input channel, so we sum its module rails (VDD\_GPU\_SOC, VDD\_CPU\_CV, and VIN\_SYS\_5V0). Both measures cover the module and exclude the carrier board. Energy is integrated over each local training task. Each board times its own training, and the server times the whole round. The difference gives each board's compute, its wait for the slowest board, and the remaining communication and aggregation overhead (Fig.~\ref{fig:hardware}a,b). The server also records global accuracy after every round, and every ten rounds it evaluates the global model on each client's local test data to measure client-level fairness.

\subsection{Multi-Objective Metrics}
\label{sec:metrics}

HIVE-FL characterizes every configuration across four system and algorithmic objectives: predictive performance, client-level fairness, training latency, and energy consumption.

\textbf{Predictive performance.} We evaluate global top-1 accuracy $A$ for FEMNIST and balanced accuracy $A_{\text{bal}}$ for Fed-ISIC2019, accounting for the latter's strong class imbalance~\cite{ogier2022flamby}.

\textbf{Client-level fairness.} Global mean accuracy can hide large performance drops on individual edge clients. To quantify client-level fairness on FEMNIST, we report the worst-decile accuracy $A_{w10}$, the mean accuracy of the lowest-scoring 10\% of all 100 clients. For the six Fed-ISIC2019 hospitals, we report the balanced accuracy of the worst-performing hospital, $A_{\text{worst}}$. Both are measured at the final round.

\textbf{Time- and energy-to-target.} Final-round accuracy alone ignores the system cost of reaching a usable model, and a single crossing of an accuracy threshold does not mean the model has converged. We therefore define the stable target round as the first round at which accuracy reaches a target $\tau$ and stays there for $w$ consecutive rounds:
\begin{equation}
r^{*}(\tau) = \min \Bigl\{ r \leq R-w+1 \,:\, \min_{0 \leq i < w} A_{r+i} \geq \tau \Bigr\},
\label{eq:stable}
\end{equation}
with $w = 5$ throughout, $\tau = 87\%$ on FEMNIST, and $\tau = 55\%$ balanced accuracy on Fed-ISIC2019. The time-to-target $T(\tau)$ is the wall-clock time up to round $r^{*}(\tau)$. The energy-to-target $E(\tau)$ is the raw energy of all boards over the same rounds, counted from receiving the global model to returning the update. It excludes waiting time, the RTX server, and the network switch, and no idle baseline is subtracted. Waiting draws only idle power and scales with time-to-target, which we report separately as $T(\tau)$. A configuration that never satisfies \eqref{eq:stable} within $R$ rounds is marked as not reaching $\tau$.

\textbf{Statistical ties.} To account for stochastic execution, every configuration is evaluated across three random seeds, and within a seed, configurations of the same model share the initialization and, except for Oort, the client-sampling sequence. Configurations are compared using a paired $t$-test with a Holm step-down correction for multiple comparisons. Two configurations are treated as statistically tied if the corrected difference is non-significant or falls below the seed-to-seed standard deviation. Decide shows tied configurations side by side, so the practitioner can choose among them, for example by model size. Ties are grouped only after the constraints are checked, so they never add or remove a feasible configuration.

\subsection{The DSE Query Engine}
\label{sec:dse}

\textbf{Design space.} For a dataset $D$, the design space is defined as the set of configurations $c = (m, f, b) \in \mathcal{M} \times \mathcal{F} \times \mathcal{B}$, where $m$ is the vision model, $f$ is the FL aggregation algorithm, and $b$ is the batch size. The cluster itself is held fixed, so recommendations are specific to this hardware. For each configuration, the database maintains empirical per-seed trajectories for accuracy, latency, and energy, alongside per-client performance and board-level telemetry profiles.

\begin{figure*}[!t]
\centering
\subfloat[Explore]{\includegraphics[height=8cm]{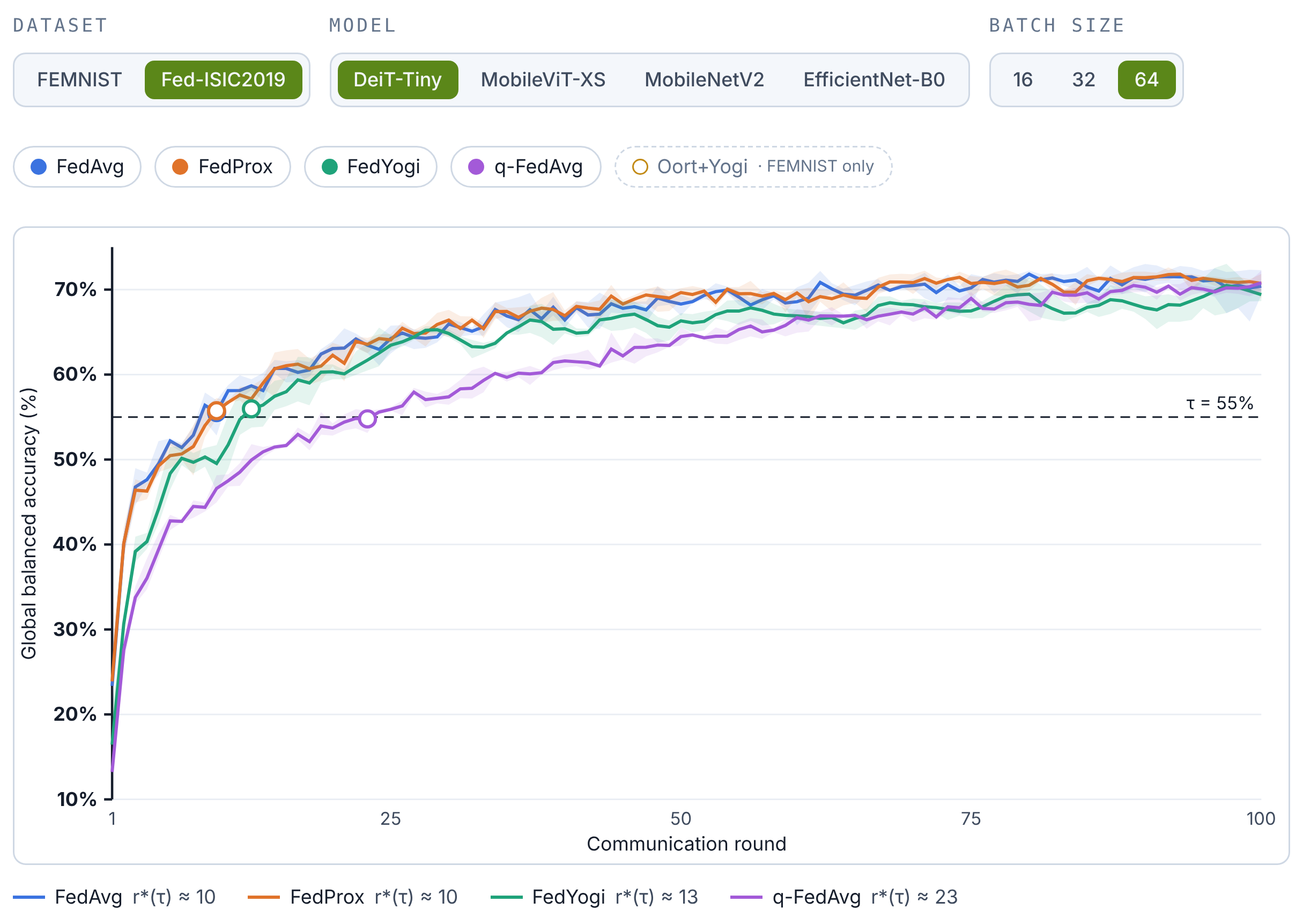}\label{fig:tool_explore}}\hfill
\subfloat[Configure (example 1)]{\includegraphics[height=8cm]{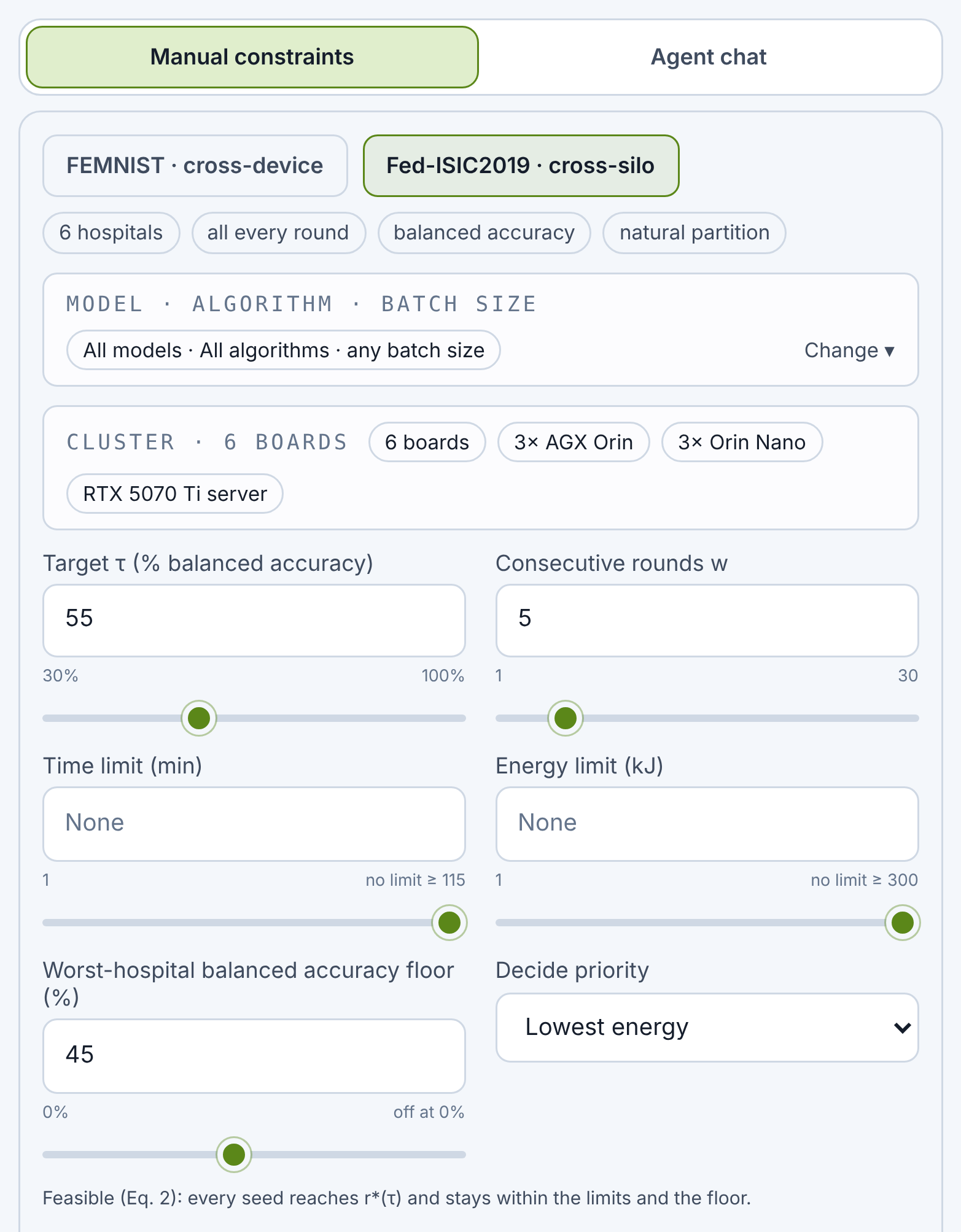}\label{fig:tool_configure}}
\caption{Explore and Configure views. (a) Fed-ISIC2019 convergence for DeiT-Tiny at $B=64$, with circles at $r^{*}(\tau)$ (FedAvg and FedProx overlap). (b) Example 1: $\tau=55\%$, $w=5$, a 45\% worst-hospital floor, and no time or energy limit.}
\label{fig:tool_views}
\end{figure*}

\textbf{Explore.} The Explore view lets practitioners inspect the measured trade-offs before setting any constraints. It shows convergence and client-level fairness over rounds, the accuracy--energy Pareto frontier, and each board's compute, waiting, and overhead time per round (Figs.~\ref{fig:cost}--\ref{fig:hardware}). In Fig.~\ref{fig:tool_explore}, for example, q-FedAvg needs about 23 rounds to hold $\tau=55\%$ on Fed-ISIC2019, twice as many as FedAvg, yet ends at the same balanced accuracy.

\begin{figure*}[!t]
\centering
\subfloat[Typed request]{\includegraphics[height=6.5cm]{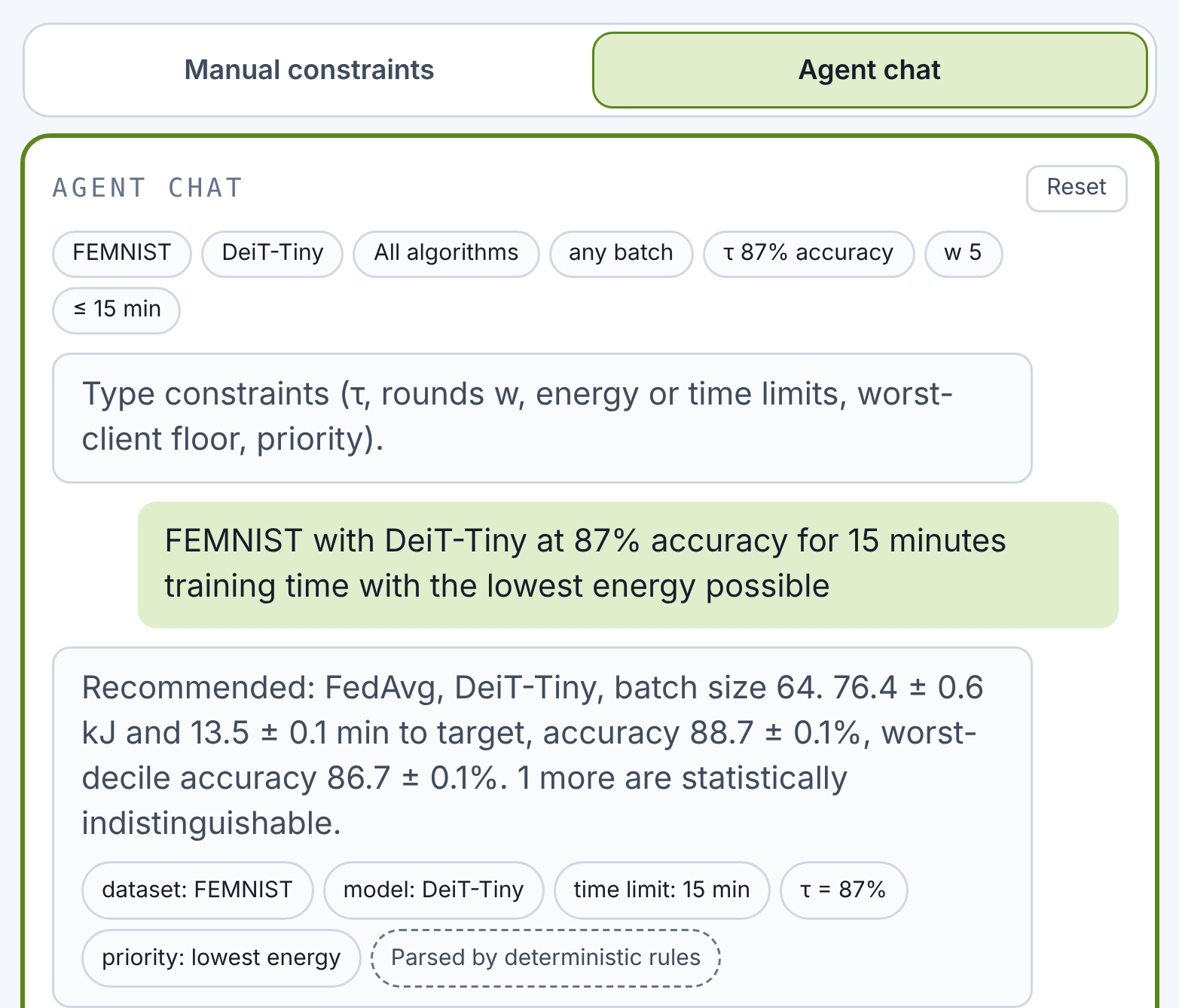}\label{fig:tool_chat}}\hfill
\subfloat[Decide]{\includegraphics[height=6.5cm]{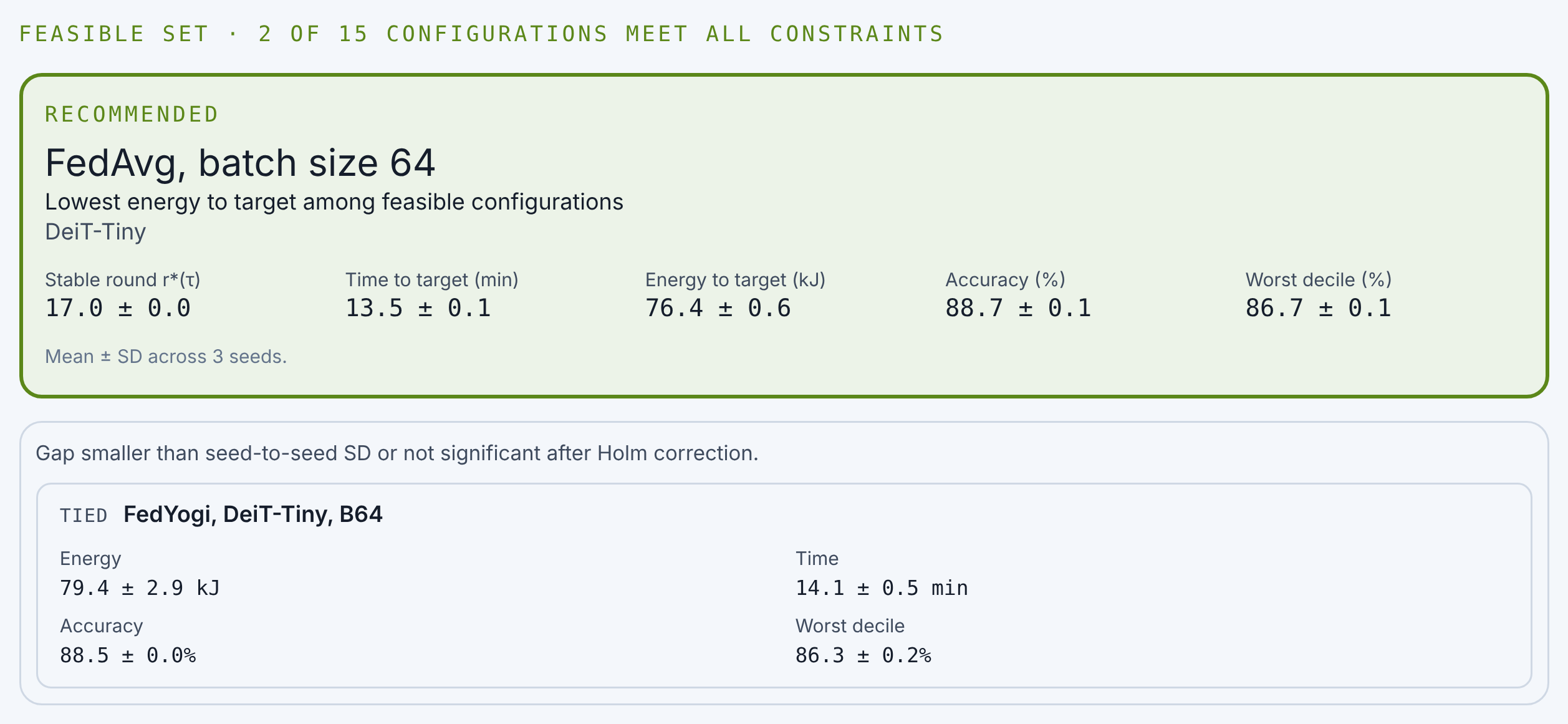}\label{fig:tool_result}}
\caption{Example 3 on FEMNIST, set by a typed request. (a) The request and the fields parsed from it. (b) FedAvg at $B=64$ is recommended, with FedYogi at $B=64$ as a statistical tie.}
\label{fig:tool_typed}
\end{figure*}

\textbf{Configure.} The Configure view translates a practitioner's deployment constraints into a formalized query comprising the dataset, the accuracy target $\tau$ and stability window $w$, a latency budget $T_{\max}$, an energy budget $E_{\max}$, and an optional floor $a_{\min}$ on final-round worst-client accuracy. The engine evaluates \eqref{eq:stable} on every profiled seed $s$ and keeps the configurations that satisfy all constraints on all seeds:
\begin{equation}
\begin{aligned}
\mathcal{C}_{\text{feas}} = \{\, c : \forall s,\ & r^{*}_{c,s}(\tau) \text{ exists},\ T_{c,s}(\tau) \leq T_{\max}, \\
& E_{c,s}(\tau) \leq E_{\max},\ a^{\text{worst}}_{c,s} \geq a_{\min} \,\}.
\end{aligned}
\label{eq:feasible}
\end{equation}
An empty $\mathcal{C}_{\text{feas}}$ means that no profiled configuration meets every requirement, which is known before any deployment. Constraints can be set with interactive controls (Fig.~\ref{fig:tool_configure}) or typed as a short request, which deterministic rules parse into the same fields (Fig.~\ref{fig:tool_chat}).

\begin{figure*}[!t]
\centering
\subfloat[Decide (example 1)]{\includegraphics[width=0.8\textwidth]{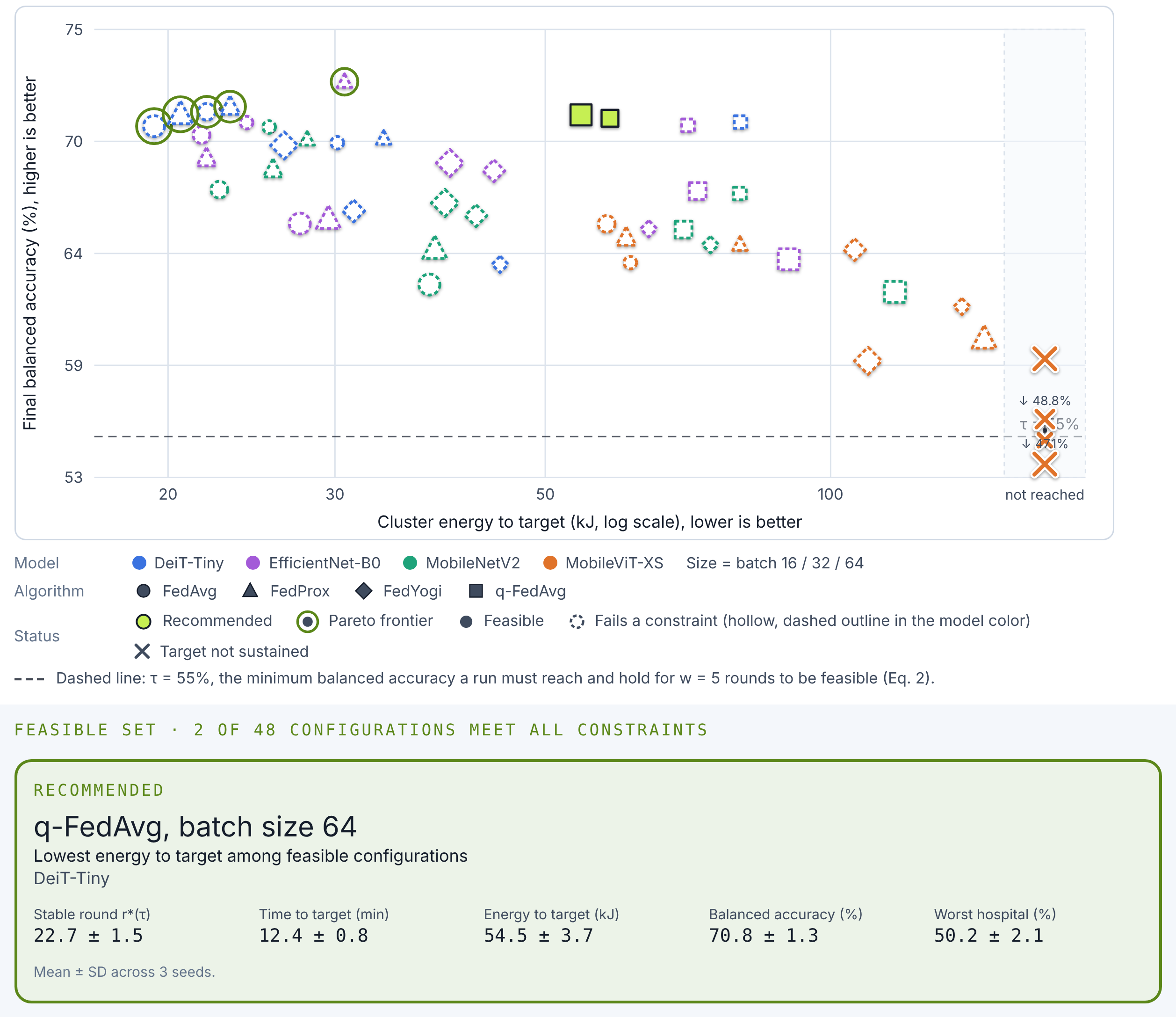}\label{fig:tool_decide}}\\[-1pt]
\subfloat[Conflict (example 2)]{\includegraphics[width=0.8\textwidth]{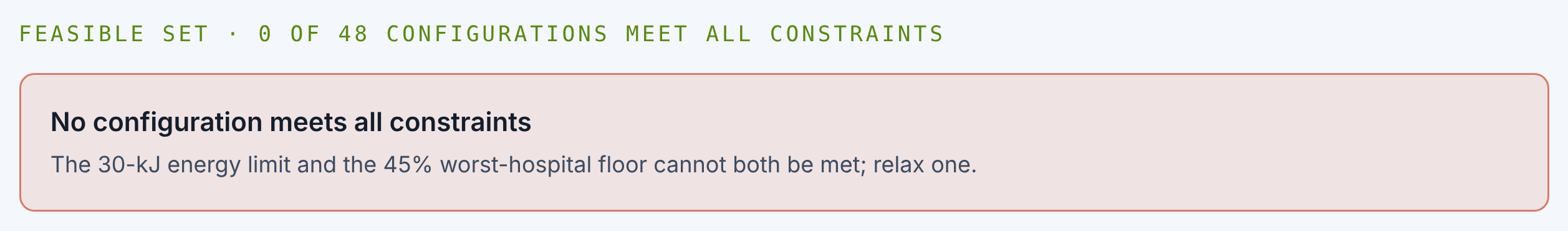}\label{fig:tool_conflict}}
\caption{Decide view on Fed-ISIC2019. (a) Example 1: two of 48 configurations are feasible, and q-FedAvg at $B=64$ is recommended. (b) Example 2 adds a 30\,kJ budget, which leaves no feasible configuration.}
\label{fig:tool_decide_fig}
\end{figure*}

\textbf{Decide.} The Decide view presents $\mathcal{C}_{\text{feas}}$ and highlights the configuration that best meets a user-specified objective, which can be time-to-target, energy-to-target, final global accuracy, or worst-client accuracy. When other feasible configurations perform within seed-to-seed noise of the selected one, Decide lists them alongside it as statistical ties, so the user can choose among equally good options. It also shows whether each recommended configuration lies on the accuracy--energy Pareto frontier, that is, whether no other configuration that reaches the target is at least as good in both energy-to-target and final accuracy and strictly better in one. Each recommended configuration is reported with its measured time, energy, and worst-client accuracy (Fig.~\ref{fig:tool_decide}).

\textbf{Worked examples.} Figs.~\ref{fig:tool_views}--\ref{fig:tool_typed} show three queries. (1) On Fed-ISIC2019, a practitioner asks for the lowest energy to hold 55\% balanced accuracy for five rounds with a 45\% worst-hospital floor. Two of the 48 configurations are feasible, and Decide recommends DeiT-Tiny with q-FedAvg at $B=64$ (55\,kJ), the case study of Sec.~\ref{sec:case_study_constraints}. (2) Adding a 30\,kJ energy budget to the same query leaves no feasible configuration, and the tool names the two constraints that conflict (Fig.~\ref{fig:tool_conflict}). (3) On FEMNIST, a request typed in plain language asks for DeiT-Tiny at 87\% within 15 minutes at the lowest energy. Only two of 15 configurations qualify, both at $B=64$. FedProx and Oort+Yogi at $B=64$ meet the budget on average but exceed it on their slowest seed, so the all-seed check of \eqref{eq:feasible} removes them. Decide recommends FedAvg (76\,kJ) and lists FedYogi (79\,kJ) as a statistical tie (Fig.~\ref{fig:tool_result}).

\section{Experimental Setup}
\label{sec:setup}

\textbf{Workloads.} We study two vision workloads that represent the two dominant FL deployment regimes. \emph{FEMNIST}~\cite{caldas2018} is a cross-device, low-heterogeneity workload of 62-class handwritten characters from 3{,}238 writers, randomly grouped into 100 clients of 32--33 writers each~\cite{li2022niid}. Eight clients are sampled per round, one per board, with client $k$ always trained on board $k \bmod 8$. \emph{Fed-ISIC2019}~\cite{ogier2022flamby,tschandl2018ham,codella2018isic,combalia2019bcn} is a cross-silo, high-heterogeneity workload of eight-class dermoscopy images naturally partitioned across six hospitals with FLamby's train/test splits, whose training sets range from 9{,}930 to 351 images. All six hospitals participate in every round, with the three largest on the AGX boards and the three smallest on Nano boards. 

\textbf{Models and algorithms.} We evaluate four ImageNet-pretrained vision models spanning two architectural classes, namely the vision transformers DeiT-Tiny~\cite{touvron2021deit} and MobileViT-XS~\cite{mehta2022mobilevit}, and the CNNs MobileNetV2~\cite{sandler2018mobilenetv2} and EfficientNet-B0~\cite{tan2019}. Every client updates all model parameters during local training. Each model is trained with five FL algorithms: FedAvg~\cite{mcmahan2017}, FedProx~\cite{li2020fedprox}, FedYogi~\cite{reddi2021}, q-FedAvg~\cite{li2020qffl}, and Oort~\cite{lai2021oort} client selection with FedYogi aggregation. Oort is evaluated on FEMNIST only, since every Fed-ISIC2019 client participates in every round.

\textbf{Training protocol.}All models train for $R=100$ federated rounds using two local epochs of SGD with momentum 0.9. Because local batch size dictates both memory footprint and energy consumption, we sweep $B \in \{16, 32, 64\}$, maintaining $B=32$ as the baseline. Learning rates and algorithm-specific hyperparameters are tuned once per model and dataset at $B=32$ via short pilot runs. Since pilot accuracy fluctuates, we adopt non-default values only if they improve accuracy by more than 1 point. We profile 78 configurations with three seeds each, 234 runs in total. The batch-size sweep covers all four models on Fed-ISIC2019 and DeiT-Tiny on FEMNIST.

\textbf{Metrics.} We report three groups of metrics, summarized in Table~\ref{tab:metrics}. Model quality is the final global accuracy $A$ on FEMNIST and the balanced accuracy $A_{\text{bal}}$ on Fed-ISIC2019, which weights each lesion class equally. Client fairness is the worst-decile client accuracy $A_{w10}$ on FEMNIST and the worst-hospital balanced accuracy $A_{\text{worst}}$ on Fed-ISIC2019. System cost is measured up to the stable round $r^{*}(\tau)$: the wall-clock time $T(\tau)$ and the cluster energy $E(\tau)$, summed over the active boards. To explain where the cost comes from, we also split each round into compute, waiting, and overhead time per board, and compare per-step and full-run cost across hardware tiers and batch sizes. All values are the mean and standard deviation over three seeds, and differences between configurations are tested with the Holm step-down correction.

\begin{table}[t]
\caption{Models, sizes, and learning rates. Size is the FP32 update exchanged each round, with the Fed-ISIC2019 head (FEMNIST differs by under 0.1\,M parameters).}
\label{tab:setup}
\centering
\scriptsize
\setlength{\tabcolsep}{3pt}
\begin{tabular}{@{}llccccc@{}}
\toprule
& & \textbf{Params} & \textbf{Size} & & \multicolumn{2}{c}{\textbf{Learning rate}} \\
\cmidrule(lr){6-7}
\textbf{Architecture} & \textbf{Model} & \textbf{(M)} & \textbf{(MiB)} & \textbf{Input} & \textbf{FEMNIST} & \textbf{Fed-ISIC2019} \\
\midrule
\multirow{2}{*}{ViT} & DeiT-Tiny       & 5.50 & 21.0 & 112 & 0.01 & 0.003 \\
                             & MobileViT-XS    & 1.94 & 7.4  & 96  & 0.01 & 0.01  \\
\midrule
\multirow{2}{*}{CNN}         & MobileNetV2     & 2.23 & 8.7  & 112 & 0.01 & 0.003 \\
                             & EfficientNet-B0 & 4.02 & 15.5 & 112 & 0.01 & 0.003 \\
\bottomrule
\end{tabular}
\end{table}

\begin{table}[t]
\caption{Summary of evaluation metrics, notation, and corresponding sections.}
\label{tab:metrics}
\centering
\scriptsize
\setlength{\tabcolsep}{3pt}
\begin{tabular*}{\columnwidth}{@{\extracolsep{\fill}}llll@{}}
\toprule
\textbf{Metric} & \textbf{Notation} & \textbf{Section} & \textbf{Figure / Table} \\
\midrule
\multicolumn{4}{@{}l}{\textit{FEMNIST}} \\
Accuracy & $A$ (\%) & \ref{sec:rq1}, \ref{sec:rq2} & Fig.~\ref{fig:cost}a; Table~\ref{tab:accuracy} \\
Worst-decile accuracy & $A_{w10}$ (\%) & \ref{sec:rq2} & Table~\ref{tab:fair_energy} \\
\multicolumn{4}{@{}l}{\textit{Fed-ISIC2019}} \\
Balanced accuracy & $A_{\text{bal}}$ (\%) & \ref{sec:rq1}, \ref{sec:rq2} & Figs.~\ref{fig:cost}b, \ref{fig:pareto}, \ref{fig:batch_arch}a \\
 & & & Tables~\ref{tab:accuracy}, \ref{tab:isic_batch} \\
Worst-hospital accuracy & $A_{\text{worst}}$ (\%) & \ref{sec:rq2}, \ref{sec:case_study_constraints} & Fig.~\ref{fig:batch_arch}b; Tables~\ref{tab:fair_energy}, \ref{tab:isic_batch} \\
\multicolumn{4}{@{}l}{\textit{Both workloads}} \\
Stable target round & $r^{*}(\tau)$ & \ref{sec:metrics} & Eq.~\eqref{eq:stable} \\
Energy to target & $E(\tau)$ (kJ) & \ref{sec:rq2}, \ref{sec:eval} & Figs.~\ref{fig:cost}c,d, \ref{fig:pareto}, \ref{fig:batch_arch}c \\
 & & & Tables~\ref{tab:fair_energy}--\ref{tab:validation} \\
Time to target & $T(\tau)$ (min) & \ref{sec:rq2}, \ref{sec:validation} & Table~\ref{tab:validation} \\
Round breakdown & s/round & \ref{sec:rq3} & Fig.~\ref{fig:hardware}a,b \\
Per-step cost & vs.\ AGX Orin & \ref{sec:rq3} & Fig.~\ref{fig:hardware}c \\
Full-run cost & vs.\ $B=32$ & \ref{sec:rq3} & Fig.~\ref{fig:hardware}d \\
\bottomrule
\end{tabular*}
\end{table}
\section{Results and Cross-Layer Characterization}
\label{sec:results}

\subsection{Predictive Performance and Algorithm Parity}
\label{sec:rq1}

Table~\ref{tab:accuracy} reports the final global accuracy for all models and algorithms at our baseline batch size ($B=32$). The main takeaway is that data heterogeneity determines whether the aggregation algorithm matters. On FEMNIST, a low-heterogeneity regime because each client pools 32--33 writers, the algorithm makes almost no difference. Whether using a vision transformer or a CNN, nearly all configurations cluster between 88.0\% and 89.1\%. After applying the Holm step-down correction, none of the algorithms significantly outperforms another with three seeds. Overall, EfficientNet-B0 reaches the highest FEMNIST accuracy (89.1\%) and DeiT-Tiny the highest Fed-ISIC2019 balanced accuracy (71.1\%).
The unbalanced, high-heterogeneity Fed-ISIC2019 workload reveals a much different dynamic. Here we find a clear split where the model architecture sets the overall global accuracy, but the aggregation algorithm decides how fair the results are for the weakest client. For overall performance, architecture is the deciding factor, with DeiT-Tiny beating MobileViT-XS by about 5.5 points of balanced accuracy under FedAvg. Yet, while most algorithms reach similar global accuracy of around 71\% on DeiT-Tiny, they treat the worst-performing hospital very differently. For instance, swapping FedYogi for q-FedAvg on DeiT-Tiny boosts the worst-hospital accuracy by nearly 13 points, from 36.8\% to 49.6\%. These algorithm choices do not transfer across models. Pairing q-FedAvg with MobileViT-XS lowers its global accuracy to 48.8\% across all our tuning attempts. This shows why practitioners must co-evaluate the model and the algorithm together, rather than in isolation.

\takeaway{Under low heterogeneity (FEMNIST), final accuracy rarely separates FL algorithms. Under high heterogeneity (Fed-ISIC2019), both architecture and algorithm matter, and some model--algorithm pairs fail outright. Where algorithms reach parity, selection must turn to system cost and client fairness.}

\begin{table}[t]
\caption{Final accuracy (FEMNIST) and balanced accuracy (Fed-ISIC2019) at $B=32$, mean $\pm$ standard deviation over three seeds. Oort is not applicable to Fed-ISIC2019.}
\label{tab:accuracy}
\centering
\scriptsize
\setlength{\tabcolsep}{2pt}
\begin{tabular}{@{}lcccc@{}}
\toprule
& \multicolumn{2}{c}{\textbf{ViT}} & \multicolumn{2}{c}{\textbf{CNN}} \\
\cmidrule(lr){2-3}\cmidrule(lr){4-5}
\textbf{Algorithm} & DeiT-Tiny & MobileViT-XS & MobileNetV2 & EfficientNet-B0 \\
\midrule
\multicolumn{5}{@{}l}{\textit{FEMNIST}}\\
FedAvg    & 88.5 $\pm$ 0.1 & 88.7 $\pm$ 0.2 & 88.4 $\pm$ 0.2 & 89.1 $\pm$ 0.2 \\
FedProx   & 88.6 $\pm$ 0.0 & 88.4 $\pm$ 0.3 & 88.5 $\pm$ 0.2 & 89.0 $\pm$ 0.1 \\
FedYogi   & 88.4 $\pm$ 0.1 & 88.0 $\pm$ 0.8 & 86.6 $\pm$ 2.0 & 88.7 $\pm$ 0.5 \\
q-FedAvg  & 88.6 $\pm$ 0.0 & 88.4 $\pm$ 0.4 & 88.7 $\pm$ 0.1 & 89.1 $\pm$ 0.2 \\
Oort+Yogi & 88.2 $\pm$ 0.2 & 88.2 $\pm$ 0.1 & 88.3 $\pm$ 0.3 & 88.0 $\pm$ 0.5 \\
\midrule
\multicolumn{5}{@{}l}{\textit{Fed-ISIC2019}}\\
FedAvg    & 70.9 $\pm$ 0.2 & 65.4 $\pm$ 1.7 & 67.1 $\pm$ 0.2 & 69.9 $\pm$ 1.0 \\
FedProx   & 71.1 $\pm$ 0.6 & 64.8 $\pm$ 0.5 & 68.3 $\pm$ 0.6 & 68.7 $\pm$ 0.3 \\
FedYogi   & 66.0 $\pm$ 1.2 & 64.2 $\pm$ 2.7 & 65.8 $\pm$ 1.5 & 68.1 $\pm$ 0.8 \\
q-FedAvg  & 70.6 $\pm$ 1.2 & 48.8 $\pm$ 4.7 & 65.2 $\pm$ 1.5 & 67.1 $\pm$ 0.6 \\
\bottomrule
\end{tabular}
\end{table}

\begin{figure*}[t]
\centering
\includegraphics[width=0.75\textwidth]{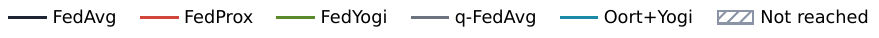}\\[-2pt]
\subfloat[FEMNIST]{\includegraphics[width=0.48\textwidth]{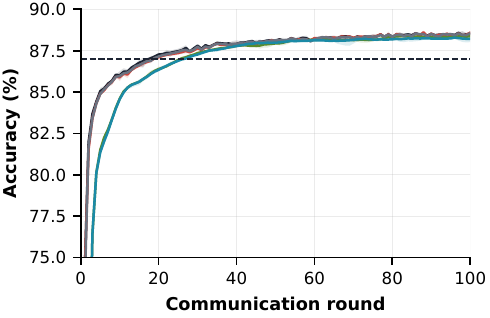}\label{fig:cost_acc_femnist}}\hfill
\subfloat[Fed-ISIC2019]{\includegraphics[width=0.48\textwidth]{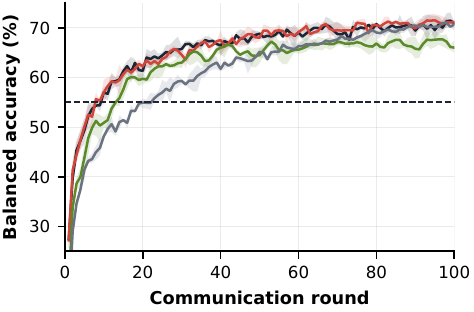}\label{fig:cost_acc_isic}}\\[-2pt]
\subfloat[FEMNIST]{\includegraphics[width=0.48\textwidth]{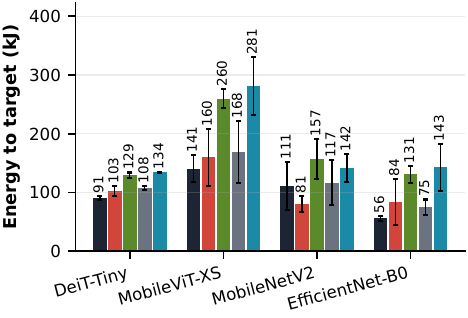}\label{fig:cost_energy_femnist}}\hfill
\subfloat[Fed-ISIC2019]{\includegraphics[width=0.48\textwidth]{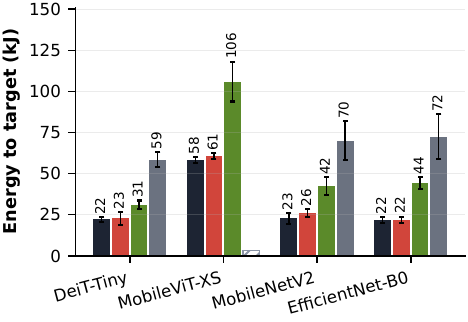}\label{fig:cost_energy_isic}}
\caption{Convergence and energy to a stable target at $B=32$. (a, b) Global accuracy per round for DeiT-Tiny on FEMNIST and Fed-ISIC2019, mean of three seeds with the seed range shaded; the dashed line is the target. (c, d) Energy-to-target up to $r^{*}(\tau)$ (87\% on FEMNIST, 55\% on Fed-ISIC2019), per model and algorithm, with error bars of one standard deviation.}
\label{fig:cost}
\end{figure*}

\begin{table*}[t]
\caption{Worst-client accuracy ($A_{w10}$ on FEMNIST, $A_{\text{worst}}$ on Fed-ISIC2019) and energy to target $E$ at $B=32$, mean of three seeds. n.r.\ = target not reached.}
\label{tab:fair_energy}
\centering
\footnotesize
\setlength{\tabcolsep}{5pt}
\begin{tabular*}{\textwidth}{@{\extracolsep{\fill}}l*{4}{cc}@{}}
\toprule
 & \multicolumn{2}{c}{\textbf{DeiT-Tiny}} & \multicolumn{2}{c}{\textbf{MobileViT-XS}} & \multicolumn{2}{c}{\textbf{MobileNetV2}} & \multicolumn{2}{c}{\textbf{EfficientNet-B0}} \\
\cmidrule(lr){2-3} \cmidrule(lr){4-5} \cmidrule(lr){6-7} \cmidrule(lr){8-9}
\midrule
\textit{FEMNIST} & $A_{w10}$ (\%) & $E$ (kJ) & $A_{w10}$ (\%) & $E$ (kJ) & $A_{w10}$ (\%) & $E$ (kJ) & $A_{w10}$ (\%) & $E$ (kJ) \\
\cmidrule(lr){2-3} \cmidrule(lr){4-5} \cmidrule(lr){6-7} \cmidrule(lr){8-9}
FedAvg & 86.4 & 91 & 86.9 & 141 & 86.4 & 111 & 87.1 & 56 \\
FedProx & 86.6 & 103 & 86.6 & 160 & 86.4 & 81 & 87.1 & 84 \\
FedYogi & 86.4 & 129 & 86.1 & 260 & 84.1 & 157 & 86.8 & 131 \\
q-FedAvg & 86.6 & 108 & 86.6 & 168 & 86.7 & 117 & 87.2 & 75 \\
Oort+Yogi & 86.2 & 134 & 86.3 & 281 & 86.3 & 142 & 86.0 & 143 \\
\midrule
\textit{Fed-ISIC2019} & $A_{\text{worst}}$ (\%) & $E$ (kJ) & $A_{\text{worst}}$ (\%) & $E$ (kJ) & $A_{\text{worst}}$ (\%) & $E$ (kJ) & $A_{\text{worst}}$ (\%) & $E$ (kJ) \\
\cmidrule(lr){2-3} \cmidrule(lr){4-5} \cmidrule(lr){6-7} \cmidrule(lr){8-9}
FedAvg & 41.6 & 22 & 38.4 & 58 & 38.4 & 23 & 38.8 & 22 \\
FedProx & 39.6 & 23 & 37.8 & 61 & 38.4 & 26 & 38.2 & 22 \\
FedYogi & 36.8 & 31 & 36.4 & 106 & 32.3 & 42 & 38.9 & 44 \\
q-FedAvg & 49.6 & 59 & 34.7 & n.r. & 40.2 & 70 & 42.7 & 72 \\
\bottomrule
\end{tabular*}
\end{table*}

\subsection{System Cost and Client-Level Fairness Trade-offs}
\label{sec:rq2}

Even when algorithms tie in final accuracy, the physical system cost required to reach that target varies by up to 2.7$\times$ (Fig.~\ref{fig:cost}), and across models by up to 5$\times$ (Table~\ref{tab:fair_energy}): on FEMNIST, every configuration in Table~\ref{tab:fair_energy} except MobileNetV2 with FedYogi lies within about one point of accuracy and two points of $A_{w10}$, yet energy to target ranges from 56\,kJ (EfficientNet-B0 with FedAvg) to 281\,kJ (MobileViT-XS with Oort+Yogi). On FEMNIST, adaptive methods like FedYogi and Oort+Yogi take 1.3--2.6$\times$ the wall-clock time to converge compared to FedAvg, depending on the model. Meanwhile, q-FedAvg reaches the target at a comparable pace but uses 13--16\% more energy over a full run. The model architecture drives similar cost swings. Over a full run at equal FEMNIST accuracy, MobileViT-XS requires 1.4$\times$ the training time and 1.3$\times$ the energy of DeiT-Tiny.

\begin{figure}[t]
\centering
\includegraphics[width=\columnwidth]{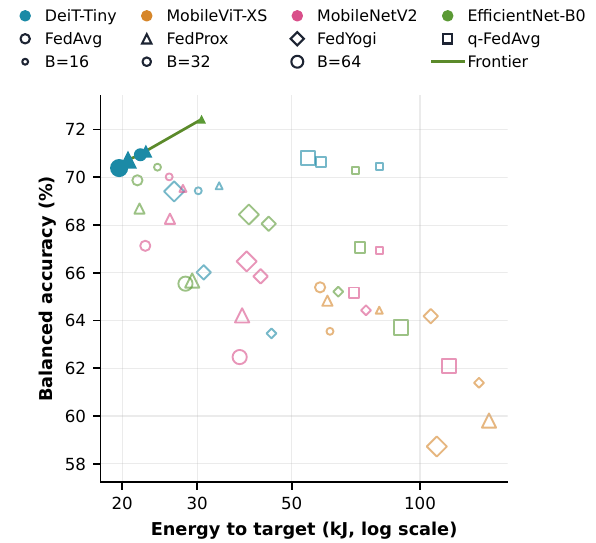}
\caption{Balanced accuracy against energy-to-target for every configuration that reaches the target on Fed-ISIC2019, as the mean of three seeds, on a log-scale energy axis. Filled markers joined by the line form the Pareto frontier, and hollow markers are dominated. Color denotes the model, shape the algorithm, and marker size the batch size.}
\label{fig:pareto}
\end{figure}

\begin{figure}[t]
\centering
\includegraphics[width=0.75\columnwidth]{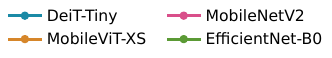}\\[-2pt]
\subfloat[Balanced accuracy]{\includegraphics[width=0.48\columnwidth]{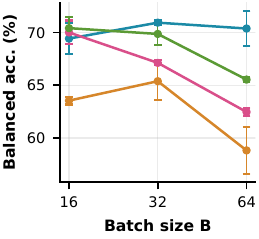}\label{fig:batch_acc}}\hfill
\subfloat[Worst hospital]{\includegraphics[width=0.48\columnwidth]{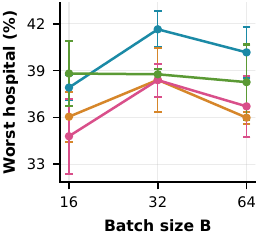}\label{fig:batch_worst}}\\[-2pt]
\subfloat[Energy to target]{\includegraphics[width=0.48\columnwidth]{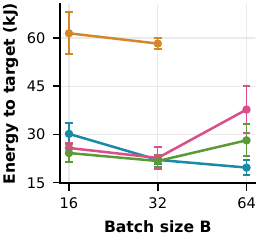}\label{fig:batch_energy}}
\caption{Batch size and architecture on Fed-ISIC2019 with FedAvg: (a) balanced accuracy, (b) worst-hospital balanced accuracy, and (c) energy to the 55\% target, mean and standard deviation over three seeds. MobileViT-XS at $B=64$ does not reach the target on every seed and is omitted in (c).}
\label{fig:batch_arch}
\end{figure}

\begin{table*}[t]
\caption{Fed-ISIC2019 batch-size sweep for all four models: balanced accuracy $A_{\text{bal}}$ (\%), worst-hospital accuracy $A_{\text{worst}}$ (\%) and energy to the 55\% target $E$ (kJ), mean of three seeds. Bold marks the most accurate configuration. n.r.\ = target not reached.}
\label{tab:isic_batch}
\centering
\footnotesize
\setlength{\tabcolsep}{3pt}
\begin{tabular*}{\textwidth}{@{\extracolsep{\fill}}ll*{4}{ccc}@{}}
\toprule
& & \multicolumn{3}{c}{\textbf{FedAvg}} & \multicolumn{3}{c}{\textbf{FedProx}} & \multicolumn{3}{c}{\textbf{FedYogi}} & \multicolumn{3}{c}{\textbf{q-FedAvg}} \\
\cmidrule(lr){3-5}\cmidrule(lr){6-8}\cmidrule(lr){9-11}\cmidrule(lr){12-14}
\textbf{Model} & $B$ & $A_{\text{bal}}$ & $A_{\text{worst}}$ & $E$ & $A_{\text{bal}}$ & $A_{\text{worst}}$ & $E$ & $A_{\text{bal}}$ & $A_{\text{worst}}$ & $E$ & $A_{\text{bal}}$ & $A_{\text{worst}}$ & $E$ \\
\midrule
DeiT-Tiny & 16 & 69.4 & 37.9 & 30 & 69.6 & 36.5 & 34 & 63.5 & 34.9 & 45 & 70.4 & 48.1 & 80 \\
 & 32 & 70.9 & 41.6 & 22 & 71.1 & 39.6 & 23 & 66.0 & 36.8 & 31 & 70.6 & 49.6 & 59 \\
 & 64 & 70.4 & 40.2 & 20 & 70.7 & 41.2 & 21 & 69.4 & 43.3 & 26 & 70.8 & 50.2 & 55 \\
\midrule
MobileViT-XS & 16 & 63.5 & 36.0 & 61 & 64.4 & 36.7 & 80 & 61.4 & 38.4 & 138 & 55.3 & 37.6 & n.r. \\
 & 32 & 65.4 & 38.4 & 58 & 64.8 & 37.8 & 61 & 64.2 & 36.4 & 106 & 48.8 & 34.7 & n.r. \\
 & 64 & 58.8 & 36.0 & n.r. & 59.8 & 38.6 & 145 & 58.7 & 39.2 & 110 & 47.1 & 36.0 & n.r. \\
\midrule
MobileNetV2 & 16 & 70.0 & 34.8 & 26 & 69.5 & 37.0 & 28 & 64.4 & 34.9 & 75 & 66.9 & 38.6 & 80 \\
 & 32 & 67.1 & 38.4 & 23 & 68.3 & 38.4 & 26 & 65.8 & 32.3 & 42 & 65.2 & 40.2 & 70 \\
 & 64 & 62.5 & 36.7 & 38 & 64.2 & 39.6 & 38 & 66.5 & 34.0 & 39 & 62.1 & 37.4 & 117 \\
\midrule
EfficientNet-B0 & 16 & 70.4 & 38.8 & 24 & \textbf{72.4} & 40.9 & 31 & 65.2 & 38.6 & 64 & 70.3 & 39.2 & 71 \\
 & 32 & 69.9 & 38.8 & 22 & 68.7 & 38.2 & 22 & 68.1 & 38.9 & 44 & 67.1 & 42.7 & 72 \\
 & 64 & 65.5 & 38.3 & 28 & 65.7 & 37.3 & 29 & 68.4 & 38.0 & 40 & 63.7 & 39.1 & 90 \\
\bottomrule
\end{tabular*}
\end{table*}

Adjusting the batch size can halve these energy costs, but doing so exposes algorithm-specific sensitivities. Raising DeiT-Tiny from $B=16$ to 64 cuts the energy-to-target on FEMNIST in half for FedAvg, FedProx, and FedYogi without hurting accuracy, since the target is reached in fewer rounds. However, q-FedAvg, tuned at $B=32$, stalls at 13.8\% accuracy on FEMNIST at $B=16$, even though it scales well on Fed-ISIC2019. On Fed-ISIC2019 the preferred batch size also depends on the architecture (Fig.~\ref{fig:batch_arch}, Table~\ref{tab:isic_batch}). DeiT-Tiny keeps its balanced accuracy from $B=32$ to 64 while its energy to target falls, whereas EfficientNet-B0, MobileNetV2, and MobileViT-XS lose 4--7 points at $B=64$, and EfficientNet-B0 with FedProx reaches the highest balanced accuracy of the study at $B=16$ (72.4\%). A likely factor is that the smallest hospitals take only a few local steps per epoch at $B=64$. Because of these algorithm-specific effects, the accuracy--energy Pareto frontier is sparse (Fig.~\ref{fig:pareto}). On the high-heterogeneity Fed-ISIC2019 workload, only five configurations survive the cut: four DeiT-Tiny configurations at $B=32$ and 64, and EfficientNet-B0 with FedProx at $B=16$, the most accurate configuration overall. On FEMNIST, EfficientNet-B0 with FedAvg stands alone on the frontier. It holds the target after about seven rounds with the lowest energy-to-target, 56\,kJ, and the highest accuracy, 89.1\%, even though its full 100-round run consumes 1.5$\times$ the energy of DeiT-Tiny. The stability window also changes decisions. If we instead stopped at the first round that reaches $\tau$, 98 of 225 runs would report an earlier round, and holding the target costs 1.2$\times$ the first-crossing energy at the median and up to 2.8$\times$. Six Fed-ISIC2019 runs cross $\tau$ but never hold it. On FEMNIST, MobileNetV2 with FedProx appears second cheapest at first crossing (62\,kJ) but needs 81\,kJ to hold the target. 
While the Pareto frontier captures efficiency, it hides a large fairness penalty on unbalanced data. On Fed-ISIC2019, the most accurate DeiT-Tiny configuration (DeiT-Tiny with FedProx, 71.1\%) leaves the weakest hospital at just 39.6\% balanced accuracy, and the most accurate configuration overall (EfficientNet-B0 with FedProx at $B=16$, 72.4\%) leaves it at 40.9\%. Switching to q-FedAvg at $B=64$ fixes this, lifting the worst hospital past 50\% with a comparable global average (70.8\% vs.\ 71.1\%). But this 10-point fairness boost is expensive, costing nearly three times the energy of FedAvg at the same batch size. Because this worst-client spread appears only on the cross-silo Fed-ISIC2019 workload, it shows that hardware efficiency can come at the direct expense of client fairness in naturally partitioned deployments.

\takeaway{Configurations with comparable global accuracy can diverge by up to 5$\times$ in energy-to-target and by over 10 points in worst-client accuracy. Because the best batch size depends on the algorithm, the architecture, and the workload, static accuracy-centric rankings fail to capture these system trade-offs.}

\begin{figure*}[t]
\centering
\includegraphics[width=0.45\textwidth]{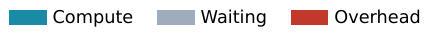}\\[-2pt]
\subfloat[FEMNIST]{\includegraphics[width=0.48\textwidth]{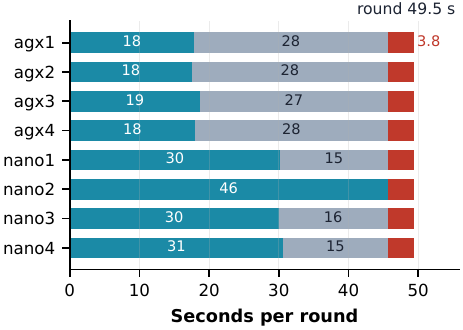}\label{fig:hw_round_femnist}}\hfill
\subfloat[Fed-ISIC2019]{\includegraphics[width=0.48\textwidth]{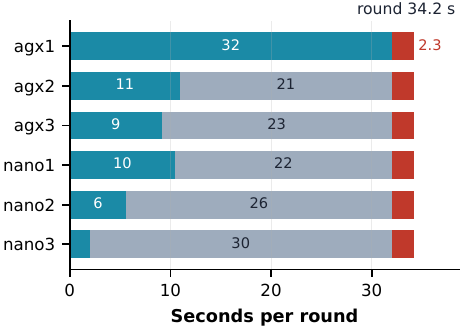}\label{fig:hw_round_isic}}\\[-2pt]
\subfloat[Per-step cost by tier]{\includegraphics[width=0.48\textwidth]{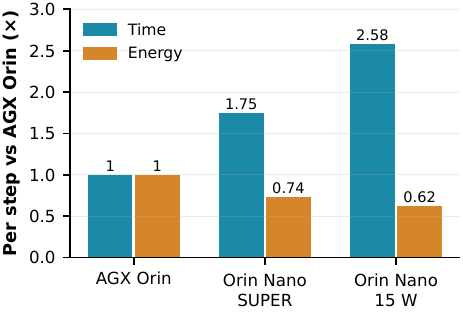}\label{fig:hw_tier}}\hfill
\subfloat[Batch size]{\includegraphics[width=0.48\textwidth]{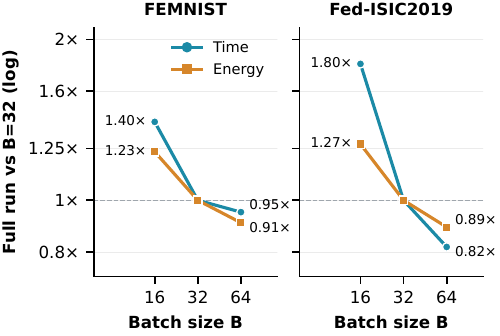}\label{fig:hw_batch}}
\caption{System bottlenecks (DeiT-Tiny, FedAvg), with (a)--(c) at $B=32$ and (d) across $B$. (c) is relative to the AGX Orin on FEMNIST and (d) to $B=32$, per workload on a log scale. nano2 is the 15\,W Orin Nano.}
\label{fig:hardware}
\end{figure*}

\subsection{Hardware Bottlenecks and Energy Profiles}
\label{sec:rq3}

Fig.~\ref{fig:hardware}a,b decomposes each round into per-board compute, waiting, and overhead. System bottlenecks are dictated by the deployment regime. On cross-device FEMNIST, where sampled clients hold similar amounts of data, the slowest tier sets the critical path, and the 15\,W Orin Nano is the straggler in every round, with a local step 2.6$\times$ slower than on the AGX Orin (Fig.~\ref{fig:hardware}c), while the Orin Nanos at MAXN SUPER limits are 1.7$\times$ slower than the AGX Orin and draw 26\% less energy per step. On cross-silo Fed-ISIC2019, the bottleneck shifts to the AGX Orin assigned to the largest hospital holding 53\% of the training data, which forms the critical path in every round irrespective of the model or algorithm. The idle share of the cluster is therefore substantial. On FEMNIST, the AGX Orin boards train for only about 36\% of each round, and on Fed-ISIC2019 the boards holding the five smaller hospitals wait for 61--88\% of it, whereas communication and aggregation add only about 2--4\,s (about 7\% of a round) over a 1\,Gbps link, since sending the 21\,MB DeiT-Tiny model to all eight boards takes about 1.5\,s at the measured 940\,Mbit/s. These straggler dynamics are consistent with the batch-size sensitivity. On FEMNIST, where the 15\,W Orin Nano governs the round duration, raising $B$ from 32 to 64 reduces run time by only 5\% (Fig.~\ref{fig:hardware}d). Conversely, on Fed-ISIC2019, where an AGX Orin acts as the straggler, the same batch-size adjustment reduces run time by 18\% and total energy consumption by 11\%.

\takeaway{The straggler is set by device capability in cross-device FL but by client data volume in cross-silo FL, and the remaining boards spend much of each round waiting. Optimizations such as a larger batch size therefore pay off only when they shorten the straggler's critical path, cutting run time by 18\% on Fed-ISIC2019 but only 5\% on FEMNIST.}

\section{DSE Case Study and Validation}
\label{sec:eval}

\subsection{Case Study: Fairness-Constrained Selection}
\label{sec:case_study_constraints}

We demonstrate how the query engine resolves competing deployment requirements on Fed-ISIC2019 using DeiT-Tiny. A practitioner optimizing for the lowest energy to reach a 55\% balanced accuracy target is directed to FedAvg at $B=64$, which needs 20\,kJ. Applying a 45\% worst-hospital accuracy floor filters out all configurations except q-FedAvg at $B=32$ and $B=64$. This surfaces q-FedAvg at $B=64$, at 55\,kJ, as the most efficient option that still serves the weakest client, as shown in the Decide view of Fig.~\ref{fig:tool_decide}. If a 30\,kJ energy budget is added alongside this fairness floor, the feasible set becomes empty, signaling that no profiled configuration meets both requirements. Expanding the search space across all four models shows that architecture also limits client-level fairness. EfficientNet-B0 with FedAvg hits the 55\% global target at 22\,kJ, the same as DeiT-Tiny at $B=32$. However, neither CNN meets the 45\% worst-hospital floor under any algorithm or batch size, with a best three-seed mean of 42.7\%. The fairness-constrained query therefore defaults back to DeiT-Tiny with q-FedAvg at $B=64$.

\begin{table}[t]
\caption{Held-out validation: constraint violations on seed 2 and median savings over accuracy-first.}
\label{tab:validation}
\centering
\footnotesize
\setlength{\tabcolsep}{3pt}
\begin{tabular*}{\columnwidth}{@{\extracolsep{\fill}}lccc@{}}
\toprule
 & \textbf{FEMNIST} & \textbf{Fed-ISIC2019} & \textbf{All} \\
\midrule
Queries tested & 252 & 196 & 448 \\
\midrule
\multicolumn{4}{@{}l}{\textit{Constraint violations on held-out seed 2}}\\
HIVE-FL & 0\% & 0\% & 0\% \\
Mean of two seeds & 0\% & 0\% & 0\% \\
Single seed & 0\% & 21\% & 9\% \\
Accuracy-first & 0\% & 20\% & 9\% \\
\midrule
\multicolumn{4}{@{}l}{\textit{HIVE-FL savings vs.\ accuracy-first}}\\
Energy to target & 6\% & 38\% & -- \\
Time to target & 5\% & 54\% & -- \\
\bottomrule
\end{tabular*}
\end{table}

\subsection{Held-out Validation}
\label{sec:validation}

\noindent To verify that these recommendations generalize beyond the profiled runs, we select configurations using seeds 0 and 1, testing their constraint satisfaction on a held-out seed 2. We sweep four accuracy targets, four energy budgets, three latency budgets, three worst-client floors, and two priorities, giving 288 queries per workload and 576 in total. Of these, 128 have an empty feasible set and are reported as conflicts, leaving 448 distinct DSE queries (Table~\ref{tab:validation}). A violation means that the selected configuration misses at least one constraint on seed 2. In 412 of these queries, the applied constraints successfully prune at least one configuration that would have otherwise met the accuracy target. Across all 448 scenarios, the configurations recommended by HIVE-FL satisfy every specified constraint on the unseen seed, including all 36 queries whose selection uses at least 80\% of a budget, since a selection must meet every constraint on both selection seeds. Of the 128 conflicts, 78 are also infeasible on the held-out seed, and the rest reflect this conservative rule. In contrast, an accuracy-first baseline violates at least one deployment constraint in 9\% of all queries, and fails 20\% of the time on the cross-silo Fed-ISIC2019 workload, whereas on FEMNIST the most accurate configuration is also the cheapest to reach the target. On Fed-ISIC2019 the accuracy-first pick is EfficientNet-B0 with FedProx at $B=16$, which is often feasible but costly. A constraint-aware baseline that checks a single seed violates a constraint in 9\% of all queries and 21\% on Fed-ISIC2019, while filtering on the mean of two seeds performs as well as HIVE-FL, so the reliability comes from using more than one seed. When both approaches yield feasible but distinct configurations, HIVE-FL achieves median energy and latency reductions of 38\% and 54\% respectively on Fed-ISIC2019, so the accuracy-first picks need 1.6$\times$ the energy and 2.2$\times$ the time, alongside 6\% and 5\% reductions on FEMNIST.

\takeaway{Evaluating the empirical design space against user constraints identifies conflicting deployment requirements before any trial-and-error deployment on hardware.}

\subsection{Testbed Limitations}
\label{sec:limitations}

Our physical cluster operates on a single wired 1\,Gbps network tier and a unified ecosystem of NVIDIA Jetson devices, so the absolute latency and energy profiles characterize this specific platform rather than edge hardware universally. Input images are resized to 96--112 pixels to accommodate constrained edge memory budgets, meaning the reported accuracies are not directly comparable to full-resolution benchmarks. Furthermore, hyperparameters are tuned using short pilot runs and held constant across batch sizes. This methodology favors algorithms with rapid initial convergence and partially accounts for the slow convergence of q-FedAvg at $B=16$ and $B=64$ on FEMNIST. The cross-silo straggler result reflects the fixed hospital-to-board assignment of Section~\ref{sec:setup}. The batch-size sweep covers all four models on Fed-ISIC2019 but only DeiT-Tiny on FEMNIST. Finally, statistical conclusions rest on three seeds per configuration.
\section{Conclusion}
\label{sec:conclusion}

HIVE-FL connects hardware-measured system cost and client fairness to deployment decisions, a link that existing FL benchmarks and tools leave to the practitioner, and demonstrates that configuration selection for federated vision on heterogeneous edge clusters cannot be reduced to static accuracy rankings. Profiling on a physical NVIDIA Jetson cluster reveals that configurations with comparable global accuracy can diverge by up to 5$\times$ in energy-to-target and by over 10 percentage points in worst-client accuracy. On a held-out seed, HIVE-FL's selections satisfy every constraint in all 448 queries, whereas accuracy-first selection fails 9\% and, on Fed-ISIC2019, needs 1.6$\times$ the energy of HIVE-FL's picks. By operationalizing these empirical hardware measurements through an interactive, constraint-aware Explore, Configure, and Decide workflow, HIVE-FL enables practitioners to  identify configurations that satisfy their accuracy, latency, energy, and fairness requirements prior to hardware deployment.
 
\section*{Acknowledgment}
Research supported by the NVIDIA Academic Grant Program using NVIDIA Jetson AGX Orin and Jetson Orin Nano. 

\bibliographystyle{IEEEtran}
\bibliography{references}
 
\end{document}